\documentclass{article}

\usepackage{arxiv}

\usepackage[utf8]{inputenc} 
\usepackage[T1]{fontenc}    
\usepackage{hyperref}      
\usepackage{url}            
\usepackage{booktabs}       
\usepackage{amsfonts}       
\usepackage{nicefrac}       
\usepackage{microtype}      
\usepackage{lipsum}		
\usepackage{graphicx}
\usepackage{doi}
\usepackage{amsmath}
\usepackage{float}
\usepackage{amsmath,amssymb}

\usepackage[
    backend=biber,
    style=phys,
    sorting=none
]{biblatex}

\AtEveryBibitem{
  \clearfield{issn}
  \clearfield{doi}
  \clearfield{url}
  \clearfield{urldate}
}

\newcommand{\FeSeS}{\ensuremath{\mathrm{FeSe}_{1-x}\mathrm{S}_{x}}}

\title{Structural determination of nematic order and its impact on transport in sulfur-doped FeSe}

\author{ 
\href{https://orcid.org/0009-0003-1452-5836}{\includegraphics[scale=0.06]{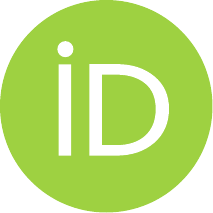}\hspace{1mm}Miriam Aldis} \\
	H. H. Wills Physics Laboratory,\\
	University of Bristol,\\
	Bristol, United Kingdom \\
	\texttt{miriam.aldis@bristol.ac.uk} \\
	\And
\href{https://orcid.org/0009-0004-5300-8855}{\includegraphics[scale=0.06]{orcid.pdf}\hspace{1mm}Petr Machovec} \\
    Faculty of Mathematics and Physics, \\
    Charles University, \\
    Prague, Czech Republic,\\
	\texttt{petr.machovec@matfyz.cuni.cz} \\
	\And
\href{https://orcid.org/0000-0001-9694-5217}{\includegraphics[scale=0.06]{orcid.pdf}\hspace{1mm}Rebecca Nicholls} \\
	H. H. Wills Physics Laboratory,\\
	University of Bristol,\\
	Bristol, United Kingdom \\
	\texttt{beckie.nicholls@bristol.ac.uk} \\
	\And
\href{https://orcid.org/0000-0003-4732-0354}
{\includegraphics[scale=0.06]{orcid.pdf}\hspace{1mm}Christopher Bell} \\
	H. H. Wills Physics Laboratory,\\
	University of Bristol,\\
	Bristol, United Kingdom \\
	\texttt{christopher.bell@bristol.ac.uk} \\
	\And
\href{https://orcid.org/0000-0002-8590-8979}
{\includegraphics[scale=0.06]{orcid.pdf}\hspace{1mm}Nigel Hussey} \\
	H. H. Wills Physics Laboratory,\\
	University of Bristol,\\
	Bristol, United Kingdom \\
    \& \\
    HFML-FELIX and  \\ Institute for Molecules and Materials,\\
	Radboud University,\\
	Nijmegen, The Netherlands \\
	\texttt{N.E.Hussey@bristol.ac.uk} \\
	\And
\href{https://orcid.org/0000-0003-3466-4430}{\includegraphics[scale=0.06]{orcid.pdf}\hspace{1mm}Jake Ayres} \\
	HFML-FELIX and  \\ Institute for Molecules and Materials,\\
	Radboud University,\\
	Nijmegen, The Netherlands \\
	\texttt{jake.ayres@ru.nl} \\
}

\renewcommand{\headeright}{Preprint}
\renewcommand{\undertitle}{Preprint}

\begin{document}
\maketitle

\begin{abstract} 
    We present temperature-dependent studies of the lattice parameters of a series of \FeSeS~ ($0\leq x\leq 0.17$) crystals via x-ray diffraction (XRD) measurements down to 2.6 K. For crystals within the nematic phase, a clear bifurcation of the $a$ and $b$ lattice parameters is observed below the structural transition temperature $T_{\mathrm{s}}$. For the S-doped samples, longitudinal electrical resistivity measurements on the same crystals were used to examine the link between the location of the local minimum in $d\rho/dT$ at or near $T_{\mathrm{s}}$ and the tetragonal to orthorhombic transition. Notably, a minimum in $d\rho/dT$ persists beyond the critical end point of the nematic phase $x_\mathrm{c} \approx 0.16$. While the location of this feature in $T$ is commonly used to determine $T_\mathrm{s}$ across the entire available range of $x$, this study reveals the need for alternative methods for determining $T_{\mathrm{s}}$ near $x_\mathrm{c}$. A tight-binding model was used to calculate the temperature-dependence of the Fermi surface based on the evolution of the lattice parameters from the XRD data, and a temperature-dependent carrier density, $n(T)$ was extracted. In FeSe the model suggests a $\sim$ $60\%$ loss of carriers with decreasing temperature below $T_{\mathrm{s}}$. The resultant loss in scattering below $T_{\mathrm{s}}$, quantified by the change in the Drude transport scattering rate $\tau_{tr}^{-1}$, can be largely attributed to the Fermi surface deformation. Our results have implications for the analysis and interpretation of multi-band transport phenomena in the \FeSeS~ system, as well as the ongoing debate regarding the possible role of critical nematic fluctuations and different scattering mechanisms on the physical properties of \FeSeS. 
\end{abstract}

\newpage

\section{Introduction}

Nematicity and magnetism are ubiquitous among unconventional and high-temperature superconductors. In most iron-based superconductors the two phases are effectively coincident and constitute two properties of a single ordered phase. As a representative example, in the iron pnictide $\text{BaFe}_2(\text{As}_{1-x}\text{P}_x)_2$ (Ba122), this ordered phase can be suppressed, and prototypical signatures of quantum criticality, including a divergent effective mass \cite{WALMSLEY2013, SHISHIDO2010, ANALYTIS2014} and $T$-linear resistivity \cite{KASAHARA2010}, are clearly observed. The iron chalcogenide FeSe is unique in that nematicity, in the absence of static magnetism \cite{MCQUEEN2009}, can be continuously suppressed through sulfur or tellurium substitution \cite{WATSON2015b} and/or the application of hydrostatic pressure \cite{SUN2016}. Static magnetic order is only stabilized at elevated pressures or at high Te substitution ($x>0.9$), although magnetic fluctuations persist to ambient pressure in \FeSeS \cite{WIECKI2018,MUKASA2023}.

The nematic transition in FeSe occurs at $T_{\mathrm{s}}\approx 90$ K, with a superconducting transition ($T_{\mathrm{c}}$) at $\sim$9 K. The nematic transition is characterized by a Fermi surface deformation from fourfold to twofold symmetry, which is accompanied by the development of significant anisotropy in the normal state \cite{BARTLETT2021} and superconducting properties \cite{SPRAU2017}. The electronic transition is strongly coupled to a coincident structural deformation of the crystal lattice from the high-$T$ tetragonal phase (lattice parameters $a, b, c$ obeying $c>a = b$) to the low-$T$ orthorhombic phase ($c>a>b$). The driving mechanism behind this transition is still debated. Most theoretical and experimental work has focused on the interplay between fluctuations of the nematic order parameter and magnetic fluctuations arising from the proximity of the higher-pressure antiferromagnetic phase \cite{MATSUURA2017,Si2023,FANFARILLO2018}. 

Independent of the driving mechanism, the effect of the change in electronic structure across $T_{\mathrm{s}}$ on transport and transport-derived properties is a key outstanding question. In FeSe, angle-resolved photoemission spectroscopy (ARPES), quantum oscillation experiments as well as two and three-band models of the magnetoresistance and Hall effect have provided evidence for a significant drop in the carrier density $n$ below $T_{\mathrm{s}}$ \cite{WATSON2015c}. However a unified picture of the impact of the structural and Fermi surface changes on the temperature dependence of the resistivity, the carrier density and the scattering rate in the stoichiometric compound is currently missing.  

An additional fascinating aspect of the iron chalcogenides is the proposed purely nematic quantum critical point (QCP) at the ($T = 0$) endpoint of the nematic ordered phase, which occurs in \FeSeS~ at $x_\mathrm{c}\approx 0.16$ \cite{HOSOI2016}. On the one hand, the resistivity exhibits behavior characteristic of quantum criticality, namely a fan of ($T$)-linear resistivity bounded at low temperatures by Fermi-liquid ($T^2$) behavior \cite{LICCIARDELLO2019a} much like phenomenology observed in the quantum critical Fe-pnictide system Ba122 \cite{ANALYTIS2014}. On the other hand, quantum oscillation measurements show no indication of a divergence of the effective mass \cite{COLDEA2019}.

This apparent contradiction is believed to be due in part to the difficulty in identifying $x_\mathrm{c}$ within a series of S-doped samples. For $x<x_\mathrm{c}$, $T_{\mathrm{s}}$ is generally determined via transport measurements by using the local minimum in the temperature derivative of the in-plane resistivity $d\rho/dT$. However when the resistive signatures are relatively broad or when $T_{\mathrm{s}}$ begins to approach the superconducting transition temperature $T_{\mathrm{c}}$ the reliability of this technique can be questioned. Indeed it remains unclear whether this particular resistive feature is truly concomitant with the nematic transition temperature as a function of $x$, and consequently whether the $T=0$ endpoint of the nematic transition coincides with the disappearance of the minimum in $d\rho/dT$. This ambiguity has left significant room for debate as to whether signatures of quantum criticality truly emanate from the endpoint of a second-order nematic phase transition, or instead reflect the influence of, for example, proximate magnetic fluctuations. There is resistive evidence that both can influence the transport behavior \cite{AYRES2022}.

To begin to address these challenges, we here combine temperature-dependent XRD and resistivity measurements on the same single crystals across a doping series spanning the nematic endpoint, allowing us to definitively determine the relationship between the minimum in $d\rho/dT$ and the actual structural transition. We find that the structural order parameter follows mean-field behavior across the doping series. Notably, when signatures of the structural transition are lost in the XRD, the minimum in $d\rho/dT$ persists. Finally, combining these measurements with an ARPES-informed tight-binding model of the Fermi surface, we use the Luttinger relation \cite{LUTTINGER1960} to estimate the temperature dependence of the carrier density $n(T)$ and (using the measured resistivity) the resulting single-band Drude scattering rate $\tau_{tr}^{-1}(T)$. This analysis indicates a substantial ($\sim60\%$) reduction in both $n(T)$ and resultant reduction in $\tau_{tr}^{-1}(T)$ below $T_{\mathrm{s}}$ that is likely essential for interpreting the transport response across the transition.

\section{Results}

The evolution of the nematic transition across the sulfur-substituted series ($0.12 \leq x \leq 0.17$) was investigated by combining temperature-dependent XRD with electrical transport measurements performed on the same single crystals. The sulfur concentration of each crystal was determined by energy-dispersive x-ray spectroscopy (EDX), providing an independent measure of the composition across the series. Temperature-dependent XRD directly resolves the orthorhombic lattice distortion associated with nematic order, allowing the structural transition temperature and order parameter to be determined directly and independently of transport. All sulfur-substituted compositions were measured under identical XRD experimental conditions (see methods for details). Data measured over coarser temperature steps were taken over a relatively large temperature range ($2.6 \, \text{K}<T<300 \, \text{K}$) with finer temperature gradations in the vicinity of $T_{\mathrm{s}}$. Separate data for $x=0$ are reproduced from Kothapalli \textit{et al.} (2016), and were taken at a synchrotron facility \cite{KOTHAPALLI2016}. Where $x=0$ data for the $c$-axis lattice parameter are needed (for example for the calculation of Fermi surface volumes), they are reproduced from Khasanov \textit{et al.} (2016) \cite{KHASANOV2010}.

\begin{figure}[!h]
	\centering
	\includegraphics[width=0.999\textwidth]{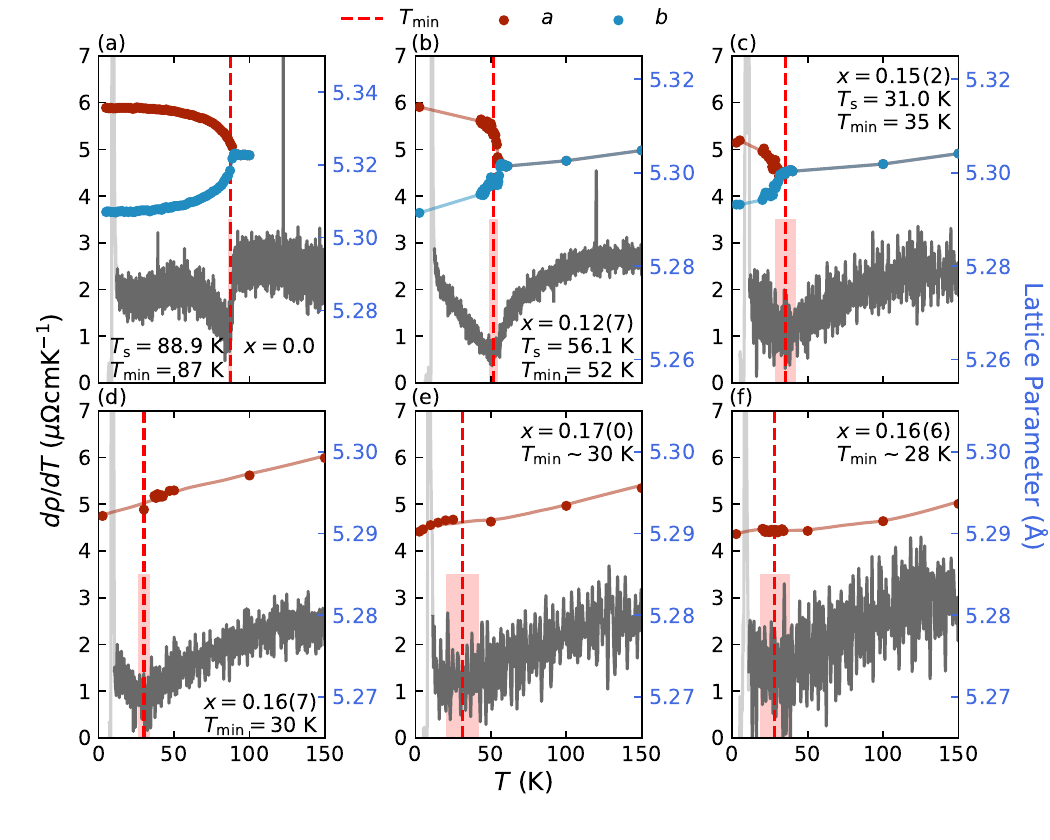}
	\caption{Comparison between signatures of the structural transition as obtained from the temperature derivative of the longitudinal resistivity and XRD-derived lattice parameters for a series of \FeSeS samples with $0 \leq x \leq 0.17$. XRD data for FeSe in panel (a) are reproduced from Kothapalli \textit{et al.}\cite{KOTHAPALLI2016}. For each panel: the dark red data and the blue data are respectively the $a$ and $b$ lattice parameters. The solid lines are guides to the eye. The gray data are the derivative of the resistivity $d\rho/dT$, with the vertical red dashed line marking the location in temperature of the minimum in $d\rho/dT$ ($T_{\mathrm{min}}$). The pale gray data denote the superconducting transition ($T\lesssim10$ K for all samples). The pale red region is the error in $T_{\mathrm{min}}$. EDX values for $x$ for each sample, as well as the best fit value of $T_{\mathrm{min}}$, are labeled on each plot. $T_\mathrm{s}$ values for each sample with $x<0.16$ are also shown.}
	\label{fig:fig1}
\end{figure}

The complete dataset is presented in Fig.~\ref{fig:fig1} in which the lattice parameters $a$ and $b$ together with the temperature derivative of the longitudinal resistivity, $d\rho/dT$, are plotted on the same axes for each sample studied. The $c$-axis data for each sample can be found in supplementary Fig.~\ref{fig:c_axis}. For samples with $x < 0.16$, the crystallographic bifurcation of $a$ and $b$ is clearly visible (dark red and blue points) at a temperature that is closely coincident with the location of a minimum in the temperature derivative $d\rho/dT$ (gray data). The temperature of the minimum in $d\rho/dT$, $T_{\mathrm{min}}$, was determined from the intersection of linear fits to the transition region and the low temperature region. The low-$T$ fitting range for each dataset was chosen to begin at a temperature at least 5 K away from the approximate location of the minimum, and end when the data deviate significantly from linearity. The pale red region demarcates the error in $T_{\mathrm{min}}$ resulting from this method. The size of the error is related to the depth and sharpness of the resistive anomaly, as well as the quantity of data available for low temperature fitting. $T_{\mathrm{s}}$ from the XRD data and $T_{\mathrm{min}}$ from the $d\rho/dT$ data are both monotonically suppressed with increasing $x$, as expected, and as is consistent with earlier studies.

For the three samples with $x \geq 0.16$, no nematic bifurcation of $a$ and $b$ was detectable even at the lowest measured temperature of $\sim$2.6 K. Despite this, the temperature derivatives for all three samples still exhibit a shallow minimum in $d\rho/dT$ that is essentially symmetric around $T_{\mathrm{min}} \approx 30$ K. In the absence of any measurable orthorhombic distortion, this minimum cannot be associated with the onset of nematic order. One possible explanation for these shallow upturns is $d\rho/dT$ is that they mark the onset of weak superconducting fluctuations at temperatures up to $\sim$30 K. Superconducting fluctuations are expected to enhance normal state conductivity, leading to a rounding of $\rho(T)$ near $T_{\mathrm{c}}$ and an increase in $d\rho/dT$ in the fluctuation regime. Superconductors that reside within the BCS-BEC crossover regime (like \FeSeS) can experience strong superconducting fluctuations that extend to temperatures considerably above $T_{\mathrm{c}}$. While the paraconductivity contributions to $\rho(T)$ do not suggest the presence of strong superconducting fluctuations, studies of the diamagnetic response in the magnetization of pure FeSe reveal the existence of superconducting fluctuations up to $T\sim 20$ K, which is consistent with the location of the low temperature upturn in $d\rho/dT$ for $x = 0$ \cite{KASAHARA2016}.

The minimum in $d\rho/dT$ might also be associated with the transition into the low-$T$ region near $x_\mathrm{c}$ where quantum critical phenomena dominate due to increasing coupling between the lattice and the electronic-nematic order parameter \cite{PAUL2017}. In this scenario, $T_\mathrm{min}$ would then be an indication of the onset of the $T^2$ resistivity that has been observed in previous studies where superconductivity is suppressed to low $T$ with the application of high magnetic fields \cite{LICCIARDELLO2019a,BRISTOW2020}.

Considering that with increasing $x$ the minima attributable respectively to the structural distortion and the fluctuation/quantum critical regime become less separated in temperature, and that the error in determining $T_\mathrm{min}$ for $x\geq0.16$ is relatively large, we conclude that for $x \sim 0.16$ it is not possible to distinguish between superconducting fluctuations, quantum critical phenomena and the structural transition from $\rho(T)$ alone.

Signatures of a minority phase with a discernible $T_{\mathrm{s}}$ were observed in some of the samples with $x \geq 0.16$, which can be attributed to doping inhomogeneity. It is expected that any variation in $x$ within a sample would be more visible in the XRD data when approaching the critical point due to the large value of $dT_{\mathrm{s}}/dx$ in this region of the phase diagram \cite{LICCIARDELLO2019a}. Therefore a crystal with $x\approx 0.16$ may contain a broader range of values of $T_{\mathrm{s}}$ compared to other samples further from the critical doping, even if the samples have a comparable spread in $x$. The absence of any signature of orthorhombicity, however, cannot be attributed to doping inhomogeneity and as such, the location of $x_c$ is not obscured.

\subsection{The Crystallographic Anomaly}
\begin{figure}[!h]
	\centering
	\includegraphics[width=0.999\textwidth]{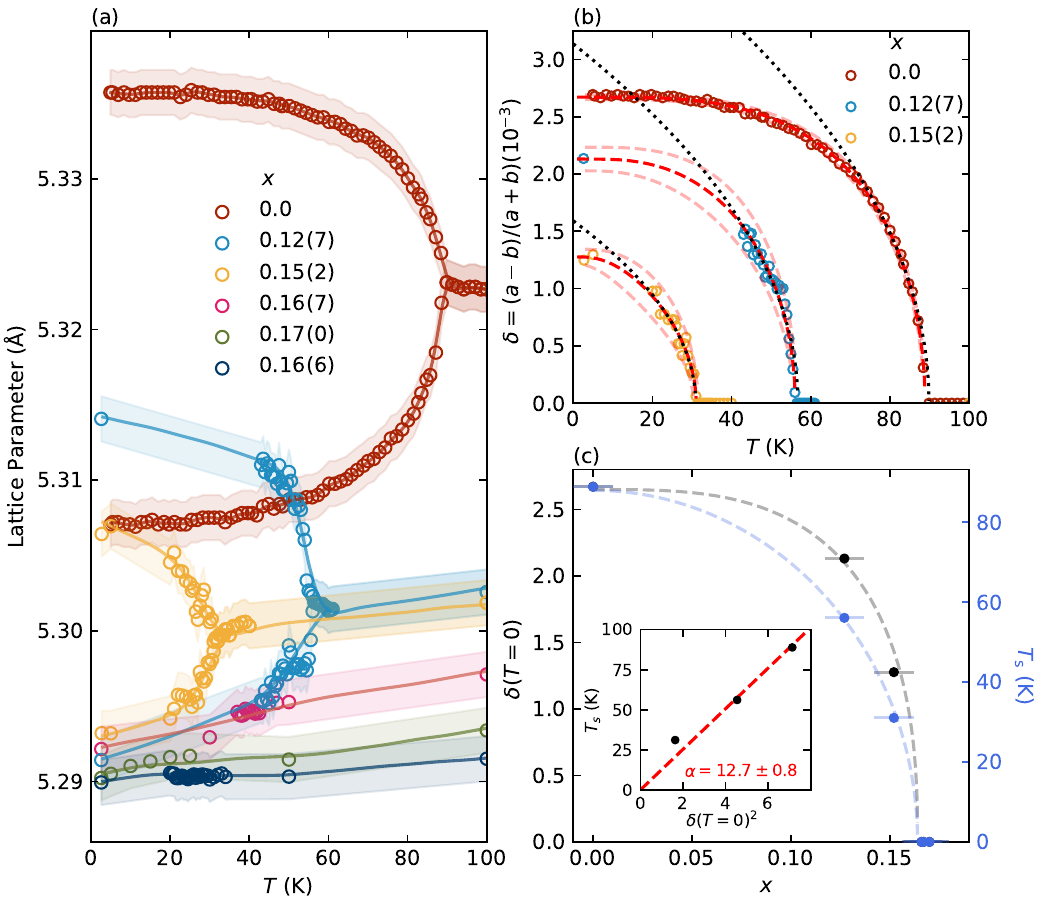}
	\caption{Analysis of the x-ray diffraction data. (a) The temperature dependence of the lattice parameters $a$ and $b$ for each sample, with data and errors for FeSe reproduced from Kothapalli {\it et al.}\cite{KOTHAPALLI2016}. The orthorhombic bifurcation is clearly visible below $T_{\mathrm{s}}$ for the three lowest values of $x$. Solid lines are guides to the eye and shaded regions represent the error. The error in $a$ and $b$ for $x>0$ is calculated from a combination of fitting error and instrumental error: each XRD peak is fitted to obtain its position, which is then used to calculate the lattice parameters (with the errors in position used as weighting factors in the calculation). The resulting root mean square error from fitting is then combined with instrumental error to obtain the error shown in the figure. (b) Temperature dependence of the orthorhombicity ($\delta = (a - b) / (a + b)$) for the three samples with a resolvable $T_{\mathrm{s}}$. Red dashed lines are closed-form mean field fits of the form given in Eq. \ref{closedform}, where $T_{\mathrm{s}}$, $\delta(T=0)$ and $\beta$ are free parameters. Pale red dashed lines are curves of the same form with each free parameter $\pm5$ standard deviations as derived from the fitting procedure, to demonstrate the fit quality. Black dotted lines are fits of the form $\delta \propto (T_{\mathrm{s}} - T)^{0.5}$ to the data within a $\sim 15$ K range below $T_{\mathrm{s}}$ for each $x$, the fits demonstrate good adherence to mean field behavior. (c) Doping dependence of $T_{\mathrm{s}}$ (blue) and $\delta(T = 0)$ (black) for the three samples with a resolvable $T_{\mathrm{s}}$. The \textit{y}-axis limits are chosen such that the points for $T_\mathrm{s}$ and $\delta(T=0)$ for FeSe coincide to highlight the correlation between these two properties. Error bars for $T_{\mathrm{s}}$ and $\delta(T = 0)$ represent one standard deviation from the best fits found to Eq. \ref{closedform}, and are smaller than the point size. Error bars for $x$ are representative of the standard spread of values from EDX measurements of each crystal. Dashed lines are guides to the eye. Inset demonstrates the approximately linear relationship between $\delta^2(T=0)$ and $T_{\mathrm{s}}$, where the red dashed line is a fit of the form $T_{\mathrm{s}}= \alpha\delta(T=0)^2$ where $\alpha = 12.7 \pm 0.8$.}
	\label{fig:parameters}
\end{figure}

The lattice parameters $a$ and $b$ are replotted in Fig.~\ref{fig:parameters}(a) as a function of temperature for various $x$. We use these to determine the orthorhombicity parameter $\delta = (a-b)/(a+b)$, which can then be normalized to the value of $\delta(T=0)$ for $x=0$ to serve as a gauge of the nematic order parameter. The resultant $\delta$ values are shown in Fig.~\ref{fig:parameters}(b) for the two samples in which nematic order was detected for $0 < x < 0.16$, together with the literature data for FeSe ($x = 0$) \cite{KOTHAPALLI2016}. The doping dependencies of $\delta(T=0)$ and $T_\mathrm{s}$, extracted from the orthorhombicity, are shown in Fig.~\ref{fig:parameters}(c). The respective $y$-axis limits have been chosen such that $T_\mathrm{s}$ and $\delta(T=0)$ overlap for FeSe, in order to compare their behaviors. Both quantities follow the same systematic trend and decrease progressively with increasing $x$. Again, we stress that the absence of any detectable orthorhombic distortion at $x\sim 0.16$ is not due to increasing disorder at higher $x$, as the onset of $\delta(T)$ below $T_\mathrm{s}$ remains very sharp even for the high $x$ value of 0.15(2) despite the fact that this sample is expected to have similar levels of disorder attributable to S-substitution.

The tetragonal to orthorhombic structural transition is characterized by a lifting of the degeneracy between uniaxial distortions along the $a$ and $b$ lattice directions. Nematic order therefore has the same symmetry class as the Ising model for ferromagnetism. Hence, the bulk-averaged $\delta(T)$ probed by XRD can be described using a mean-field equation for a two-state order parameter, analogous to the mean-field solution of the Ising model, given by:
\begin{equation}
    \delta(T) = \tanh\left[\frac{1}{k_{\mathrm{B}} T}\left(J_{\mathrm{z}}\frac{\delta}{\delta(T=0)} + h\right)\right]\delta(T = 0) \, , \label{selfconsistentmf}
\end{equation}
 where $J_{\mathrm{z}} = k_{\mathrm{B}} T_{\mathrm{s}}$ is the coupling constant and $h$ is an externally applied uniaxial stress \cite{BARTLETT2021,SANCHEZ2022}. The effect of finite $h$ is to stretch the transition region such that the orthorhombicity develops a tail that extends to temperatures above $T_{\mathrm{s}}$ before falling to zero. For a mean-field like order parameter without an external field, there should be no observable tail above $T_{\mathrm{s}}$. This phenomenon has previously been observed in various Fe-pnictide superconductors, where the transition width of $\delta(T)$ measured via neutron resonance spin echo and Larmor diffraction shows a significant increase under the application of uniaxial pressure \cite{LU2016}. Since we apply negligible stress in our study we assume that $h \approx 0$. This assumption is corroborated by the lack of observable broadening above $T_{\mathrm{s}}$ in $\delta(T)$ for any of the samples [Fig.~\ref{fig:parameters}(b)]. Near $T_{\mathrm{s}}$ a mean-field order parameter $m$ behaves as $m \propto(T_{\mathrm{s}} - T)^{0.5}$. We show in Fig.~\ref{fig:parameters}(b) (dotted black lines) that for each sample $\delta$ follows this form closely within a $\sim15$ K window below $T_{\mathrm{s}}$, demonstrating that the mean-field treatment is appropriate for this system.

For further analysis of the transport properties it is necessary to obtain a reliable fit to the full temperature dependence of $\delta$. To this end we use a closed-form approximation for the mean-field equation shown in Eq.~\ref{selfconsistentmf} with $h=0$:
\begin{equation}
    \delta = \tanh\left[\beta\left(\frac{T_{\mathrm{s}}}{T}-1\right)^{0.5}\right]\delta(T = 0), \label{closedform}
\end{equation}
where $\beta$ is a free parameter that controls the steepness of the slope of $\delta(T)$ near $T_{\mathrm{s}}$ and therefore the temperature at which the expression saturates. The results of the fit for each sample are shown as red dashed lines in Fig.~\ref{fig:parameters}(b). Pale red dashed lines are curves of the same form with each free parameter $\pm5$ standard deviations. For true mean field behavior, Eq.~\ref{closedform} gives $\beta=\sqrt{3}$. We stress that the purpose of varying $\beta$ is to improve the fit quality near $T_{\mathrm{s}}$ for subsequent analysis, while maintaining the saturating behavior of $\delta$ at low $T$. The systematic decrease in the extracted value of $\beta$ (from 1.89 for $x$ = 0 to 1.25 for $x$ = 0.15, see supplementary information Table 2), may be related to the increased sensitivity of $T_{\rm s}$ to any spread in doping present in the sample as $x$ approaches $x_\mathrm{c}$. Additionally, internal strains associated with domains of different doping would likely be relatively more significant, and result in a tail of non-zero $\delta$ beyond $T_\mathrm{s}$ \cite{BARTLETT2021,SANCHEZ2022,LU2016}. There is some indication of such tails for the $x= 0.12(7)$ and $x=0.15(2)$ samples, as seen in the raw data shown in Fig.~\ref{fig:parameters}(a), however higher resolution data are required to properly analyze these features.

\begin{figure}[!h]
	\centering
	\includegraphics[width=0.999\textwidth]{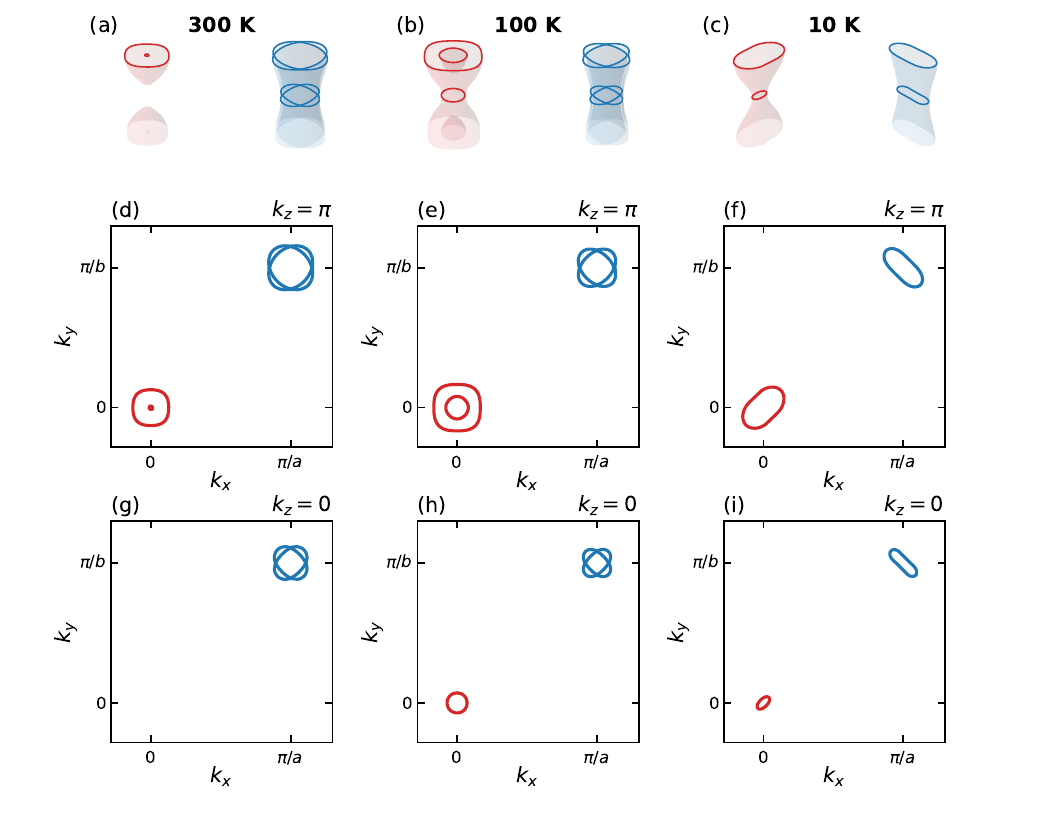}
    \caption{The temperature evolution of the Fermi surface of pure FeSe obtained from ARPES-derived tight-binding modeling by Rhodes {\it et al.} \cite{RHODES2017a,RHODES2021}. The top row, panels (a), (b) and (c) depict the three-dimensional Fermi surface at 300 K, 100 K and at 10 K, respectively. Hole pockets are shown in red and are centered around the (0,0) point and electron pockets are shown in blue and centered around ($\pi,\pi$). Solid lines are the profiles at $k_z = 0$ and $k_z = \pi$. For visual clarity, the 3D representations have been scaled and do not reflect their true size with respect to the Brillouin zone. Panels (d) to (i) show two-dimensional cuts through the Fermi surface correctly scaled to the Brillouin zone at fixed values of $k_z$ as indicated, for the three temperatures shown in (a), (b) and (c). The axes in panels (d-i) are given in units of $\pi/a$ or $\pi/b$. For samples with finite $x$, the Fermi surface presented in panels (b, e, h) is taken to be representative of the Fermi surface at $T = T_{\mathrm{s}}$ where $T_{\mathrm{s}}$ is suppressed with temperature. As detailed in the main text, the zero-temperature Fermi surface of FeSe is assumed to be equivalent to the Fermi surface at $T= 10$ K as shown in panels (c, f, i) due to the saturation of the measured structural order parameter plotted in Fig. \ref{fig:parameters}(b).
    }
\label{fig:tight_binding}
\end{figure}

\subsection{Tight Binding and the Fermi Surface}

To analyze the measured temperature-dependent resistivity further, we require a quantitative estimate of how the carrier density $n$ evolves across the nematic transition. We obtain this from the tight-binding model of Rhodes {\it et al.}~\cite{RHODES2017a, RHODES2021}, which reproduces the electronic structure of pure FeSe as determined by ARPES, and calculate the Fermi surface at three representative temperatures: 300~K and 100~K, both in the tetragonal phase, and 10~K deep in the nematic phase (Fig.~\ref{fig:tight_binding}). Alternative Fermi surface geometries have been proposed, notably those that informed quantum oscillation studies~\cite{COLDEA2019}, but the qualitative evolution of the total Fermi volume with temperature is expected to be relatively robust across such proposals.

The Fermi surfaces are calculated with the 10-orbital tight-binding model of Eschrig and Koepernik~\cite{ESCHRIG2009}, using the parameters of Rhodes {\it et al.}~\cite{RHODES2021}, including interlayer hopping and spin--orbit coupling. Nematic order is incorporated by adding four symmetry-allowed $C_4$-breaking terms to the tetragonal Hamiltonian---onsite and non-local anisotropic $d_{xz}/d_{yz}$ hopping, and a non-local $d_{xy}$ term producing anisotropic nearest-neighbor hopping---together with an additional onsite (Hartree) shift of the $d_{xy}$ band required to position it correctly relative to the Fermi level. The formalism and coefficients of these terms are taken from Ref.~\cite{RHODES2021} (Eqs.~10--12). As the nematic order parameters grow, these terms distort the Fermi surface from $C_4$ to $C_2$ symmetry, and with sufficient nematicity one electron band is pushed above the Fermi level and one hole band below it. For the low-temperature (10~K) nematic state, the chemical potential $\mu = 23.3$~meV is fixed by charge compensation, $n_e = n_h = 0.0138$ carriers per two-Fe unit cell. The resulting Fermi surface, Fig.~\ref{fig:tight_binding}(c), (f) and (i), reproduces the experimentally observed topology~\cite{WATSON2017, RHODES2020}: a single, highly anisotropic (``peanut-shaped'') electron pocket and a single anisotropic hole pocket. Although the ARPES data were measured at 10~K, the orthorhombicity (and therefore the nematic order parameter) has saturated by this temperature [Fig.~\ref{fig:parameters}(b)], therefore this Fermi surface is taken as representative of pure FeSe at $T = 0$.

For the tetragonal phase we use the same tight-binding parameters with the nematic and Hartree terms set to zero, and take the chemical potentials reported in Ref.~\cite{RHODES2017a}: $\mu = 12$~meV at 100~K and $\mu = 22$~meV at 300~K. Between 300~K and 100~K (just above $T_{\mathrm{s}}$ for pure FeSe) the Fermi surface therefore evolves primarily through a shift in its chemical potential; unlike the 10~K case, these Fermi surfaces are not constrained to be charge-compensated. At 300~K, as shown in Fig.~\ref{fig:tight_binding}(a), (d) and (g), the Fermi surface is consistent with ARPES~\cite{RHODES2017a}, consisting of two electron pockets at $(\pi,\pi)$, both open along $k_z$, and one hole pocket at $(0,0)$, closed along $k_z$. The maximum of a second hole band lies close to the Fermi energy at $k_z = \pi$. Lowering $\mu$ by 10~meV to its 100~K value, as shown in Fig.~\ref{fig:tight_binding}(b), (e) and (h), shrinks the electron pockets and expands the hole pockets: the existing hole pocket opens along $k_z$, and the second hole band rises above the Fermi level to form an additional closed hole pocket, giving two hole and two electron surfaces in total.

To model the series of sulfur-doped samples, we make the simplifying assumption that the Fermi surface topology at 300 K does not evolve significantly with doping. For the Fermi surface at $T_{\mathrm{s}}$ for $x>0$, we take the $T=100$ K Fermi surface of FeSe as representative of the tetragonal-like Fermi surface reached at $T=T_{\mathrm{s}}$. This process is supported by ARPES measurements showing that the Fermi surface of a non-nematic $x=0.18$ sample at 10 K closely resembles that of the $x=0$ sample at 100 K \cite{REISS2017}, confirming that the underlying (non-nematic) electronic structure changes little with doping. This is nonetheless a simplification, and we expect it to affect primarily the quantitative magnitude of $n(T)$ rather than its qualitative temperature dependence or the overall magnitude of the drop below $T_{\mathrm{s}}$.

\begin{figure}[t]
	\centering
	\includegraphics[width=0.5\textwidth]{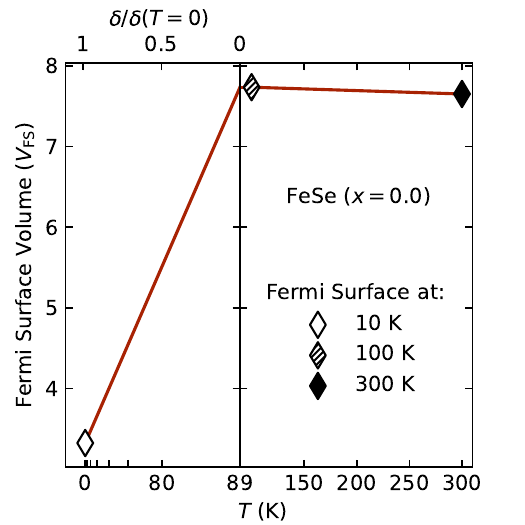}
    \caption{Plot demonstrating the estimation of $V_\mathrm{FS}(T)$ from the tight-binding Fermi surfaces and $\delta(T)$ for FeSe. $V_\mathrm{FS}(T)$ has been normalized with respect to the lattice parameters of FeSe to allow for rescaling with measured values of $a$ and $b$ for $x>0$, it is therefore unitless. Diamonds mark the locations in temperature of the Fermi surface volumes as calculated using the tight binding model (see Fig.~\ref{fig:tight_binding}), and the central \textit{y}-axis marks the location in temperature of $T_\mathrm{s}$ ($ \approx 89$ K). Between 300 K and $T_\mathrm{s}$ the temperature dependence of $V_\mathrm{FS}$ is set by the change in the chemical potential of the system, which in the simplest case results in a linear form of $V_\mathrm{FS}(T)$ over this temperature range. We assume that the Fermi surface at 100 K and the Fermi surface at $T_\mathrm{s}$ are equivalent within experimental error. Between $T_\mathrm{s}$ and 0 K the Fermi surface shrinks markedly with a $T$ dependence that is assumed to follow that of the structural order parameter $\delta/\delta(T=0)$. The \textit{x}-axis between 0 K and $T_\mathrm{s}$ has been consequently re-scaled to reflect this, with axis ticks positioned at 10 K intervals. Due to the saturation of $\delta(T)$ at low $T$, the 0 K Fermi surface is taken to be equivalent to the 10 K Fermi surface shown in Fig.~\ref{fig:tight_binding}(c)(f)(i).
    }
\label{fig:delta_to_T_diagram}
\end{figure}

As is clear from Fig.~\ref{fig:parameters}, and in agreement with ARPES experiments, the magnitude of the nematic distortion attained at low $T$ decreases with increasing $x$ \cite{WATSON2015b}. This is expressed more quantitatively in the measured reduction in the saturation orthorhombicity $\delta_x(T=0)$ shown in Fig.~\ref{fig:parameters}(b) and (c). Therefore we can define the 0 K saturation value of the Fermi surface distortion as $\delta_x(T = 0)/\delta_{x=0}(T=0)$ for each $x>0$, which in turn defines the $x$-dependent 0 K Fermi surface. The decreasing value of $\delta_x(T = 0)/\delta_{x=0}(T=0)$ with increasing $x$ functionally means that the Fermi surface is expected to shrink and distort less between $T_\mathrm{s}$ and 0 K at higher $x$. The Fermi surface for each S-substituted sample is thus defined at $T = 0$ K, $T_\mathrm{s}$ and 300 K with respect to the tight-binding $x = 0$ Fermi surface shown in Fig.~\ref{fig:tight_binding}. 

The $T$ dependence of the Fermi surface volume $V_\mathrm{FS}$ above $T_\mathrm{s}$ is dominated by a shift in the chemical potential \cite{RHODES2017a}, which in the simplest case causes $V_\mathrm{FS}(T)$ to increase slightly in a linear fashion between 300 K and $T_\mathrm{s}$. Between $T_\mathrm{s}$ and 0 K $V_\mathrm{FS}$ drops steeply as the shrinking of the electron pockets overcomes the concomitant growth of the contributions from the hole pockets. To scale this effect correctly in temperature, we note that the Fermi surface distortion and therefore the decrease in $V_\mathrm{FS}$ is proportional to the growth in $\delta(T)$, giving a highly non-linear $T$-dependence of $V_\mathrm{FS}$ that is set by the nematic order parameter. A plot of $V_\mathrm{FS}(T)$ for $0$ K $\leq T \leq 300$ K for $x = 0$ is shown in Fig.~\ref{fig:delta_to_T_diagram}, highlighting the contrasting behavior above and below $T_\mathrm{s}$. Note that the value of $V_\mathrm{FS}$ shown in Fig.~\ref{fig:delta_to_T_diagram} is the Fermi surface volume for $x = 0$ normalized with respect to the lattice parameters (with the Fermi surfaces depicted in Fig.~\ref{fig:tight_binding} rescaled with $a=b=c=1$). $V_\mathrm{FS}$ for each temperature is then calculated by finding the volume of a three-dimensional triangular mesh constructed from the tight binding results, which give coordinates in $k_x$ and $k_y$ at finite intervals in $k_z$.

We use the measured lattice parameters [Fig.~\ref{fig:parameters}(a), supplementary Fig.~\ref{fig:c_axis}] and the form of $\delta(T)$ for each $x<x_\mathrm{c}$ [Fig.~\ref{fig:parameters}(b)] to obtain a $T$ and $x$ dependence of $V_\mathrm{FS}$ for $0$ K $\leq T \leq 300$ K that reflects both the mean-field nature of the nematic order parameter and the considerable change in the Fermi surface beyond $T_{\mathrm{s}}$. For pure FeSe we once again use the lattice parameters from Kothapalli \textit{et al.} \cite{KOTHAPALLI2016} for $a$ and $b$, but as Ref. \cite{KOTHAPALLI2016} does not include $c$-axis data we use those from Khasanov \textit{et al.} \cite{KHASANOV2010} for $c$. As the Fermi surface volume is inversely proportional to the unit cell volume, $V_\mathrm{FS}$ increases as a function of $x$ at all temperatures.

\subsection{Effect on Transport}
\begin{figure}[!h]
	\centering
	\includegraphics[width=0.999\textwidth]{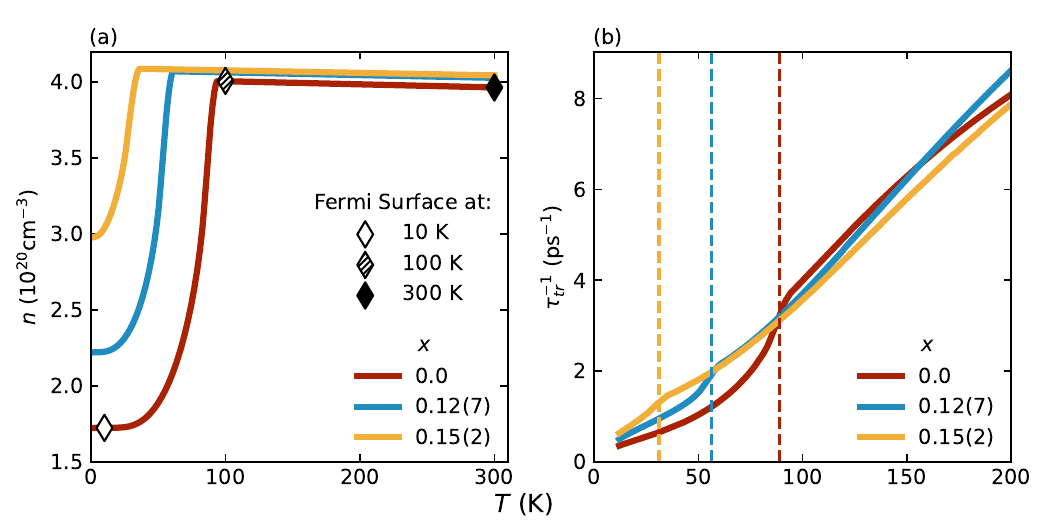}
    \caption{(a) Estimated carrier density of each sample with $x<0.16$ as a function of temperature, calculated using the $T$-dependence of the orthorhombic order parameter $\delta/\delta(T=0)$ for each $x$ and tight-binding values for the Fermi surface volume. Diamonds correspond to $n(T)$ calculated via Luttinger's theorem from the three tight-binding Fermi surface volumes at specific temperatures shown in Fig.~\ref{fig:tight_binding}. A  5 K  wide rolling Gaussian smoothing function has been applied to each curve to represent the finite width of the transition in real samples. (b) Transport scattering rate ($\tau_{tr}^{-1}$) calculated from the carrier density shown in (a) and the measured resistivity for each sample using Eq. ~\ref{Drude_eq}. The $\tau_{tr}^{-1}(T)$ data have been limited to $T>20$ K due to the effects of superconducting fluctuations on $\rho(T)$ below this point. Colored vertical dashed lines mark $T_\mathrm{s}$ for each sample as calculated from the fits to the $\delta(T)$ data shown in Fig. ~\ref{fig:parameters}(b).  
    }
\label{fig:drude_temperature}
\end{figure}

The temperature and doping evolution of the total Fermi volume $V_\mathrm{FS}(T)$ is a key result of the tight-binding modeling described above, as it allows us to estimate a temperature-dependent carrier density $n(T)$ via Luttinger's theorem \cite{LUTTINGER1960}. The resulting $n(T)$ curves for each $x$ are shown in Fig.~\ref{fig:drude_temperature}(a) and show a drop in $n$ beyond $T_{\mathrm{s}}$ commensurate with the drop in $V_\mathrm{FS}(T)$. Diamonds correspond to $n(T)$ for $x = 0$ at 10 K, 100 K and 300 K, which are values directly carried forward from the tight binding calculations. The magnitude of the change in $n$ between $T_{\mathrm{s}}$ and $T=0$ decreases strongly with increasing $x$, which corresponds to the smaller degree of Fermi surface distortion. Variations with $x$ above $T_{\mathrm{s}}$ are due to the differences between the lattice parameters of the different samples, and the temperature dependence is a direct result of the chemical potential changes.

Having established $n(T)$ from the Fermi volume, we can obtain an approximate estimate for the mean transport scattering rate $\tau_{tr}^{-1}$ for each of the samples using the single band Drude expression:
\begin{equation}
    \sigma = \frac{ne^2\tau_{tr}}{m^\ast} \label{Drude_eq}
\end{equation}
where the conductivity $\sigma = 1/\rho$ and only $n$, $\tau_{tr}$ and the resistivity $\rho$ are taken to be temperature dependent. The effective mass is fixed at $m^\ast = 6 m_e$, the approximate band-averaged quasiparticle mass measured directly by quantum oscillation experiments on FeSe~\cite{COLDEA2019}. For these calculations $\rho$ is the measured resistivity for each sample and $n$ has been additionally smoothed using a 5 K wide Gaussian rolling window. This simulates the finite width in $T$ of the structural transition due to defects and doping inhomogeneity present in real samples. For each $x<x_\mathrm{c}$, curves of $\tau_{tr}^{-1}$ are shown in Fig. ~\ref{fig:drude_temperature}(b). The scattering rate monotonically decreases with decreasing $T$, with a drop below $T_{\mathrm{s}}$ that has a location and magnitude that corresponds to the behavior of $n(T)$ with $x$.  Through this analysis, we deduce that the decrease in $V(T)$ across $T_{\mathrm{s}}$ has a significant impact on transport properties and is therefore a necessary component of any interpretations thereof.

\section{Discussion}
\subsection{Locating the Structural Transition in Temperature}
The comparison between the resistive anomaly and the splitting of the lattice parameters as a function of $x$ shown in Fig.~\ref{fig:fig1} indicates that the presence of a resistive minimum, even one that is easily locatable within a fairly narrow temperature range, does not imply that a sample undergoes a structural transition. This is most obvious when comparing, for example, Fig.~\ref{fig:fig1}(c) and Fig.~\ref{fig:fig1}(d): both of these samples exhibit clear minima in $d\rho/dT$ located at very similar temperatures (35 K and 30 K), but only the sample in Fig.~\ref{fig:fig1}(c) undergoes a structural transition as revealed by XRD. Indeed, the form of d$\rho$/d$T$ for $x$ = 0.15 ($T_s$ = 31 K, Fig. 1(c)) and $x$ = 0.16 ($T_s$ < 2.6 K, Fig. 1(d)) is essentially identical to within our experimental uncertainty. Low $T$ superconducting fluctuations and phenomena associated with the quantum critical point at $x_\mathrm{c}\approx0.16$ are likely to obscure the minimum in $d\rho/dT$ associated with the onset of nematicity as $x$ approaches $x_\mathrm{c}$. From our data a small minimum persists in samples with $x>x_\mathrm{c}$ at $T\sim$30 K, giving a first approximation of the temperature range within which factors other than the evolution of the nematicity determine the form of $\rho$. This is consistent (within error) both with magnetization measurements of the superconducting fluctuation region \cite{KASAHARA2016} and high field measurements probing the quantum critical transport behavior \cite{LICCIARDELLO2019a}. Distinguishing these effects is beyond the scope of this work, though we note that the minimum in d$\rho$/d$T$ persists even in a large field of 35 T \cite{LICCIARDELLO2019a}, indicating that superconducting fluctuations alone cannot be responsible for the rise in d$\rho$/d$T$ at low $T$.

The general conclusion is that for samples with $x\sim0.16$, the resistive minimum is a poor metric for either locating $T_{\mathrm{s}}$ or arguing for its absence. Equally, when the structural transition is present but the orthorhombic distortion is weak, as for $x = 0.15(2)$, one cannot automatically attribute the resistive minimum to the nematic transition. However for $x<0.15$ the structural transition coincides with a deep, asymmetric resistive minimum to within the fitting error. We can therefore state that for $0\leq x < 0.15$ and $50$ K $\leq T_\mathrm{min} \leq 90$ K, $T_{\mathrm{s}}$ can be reliably determined purely from resistivity measurements.

\subsection{Mean-Field Orthorhombicity}
As shown in Fig.~\ref{fig:parameters}(b), $\delta(T)$ for all three nematic crystals reliably follows a mean-field form. The fitting results for $\delta(T=0)$ and $T_{\mathrm{s}}$ are shown in Fig.~\ref{fig:parameters}(c), where the two parameters track each other closely as a function of $x$. This makes intuitive sense: if the structural distortion is smaller, less energy is needed to escape the (shallower) potential well of the low-temperature orthorhombic ground state, resulting in a lower $T_{\mathrm{s}}$. From Ginzburg-Landau theory for a second order, mean-field-like phase transition, $T_{\mathrm{s}}$ is expected to be proportional to the square of $\delta(T=0)$. The inset to Fig.~\ref{fig:parameters}(c) shows a straight line fit of the form $T_{\mathrm{s}}= \alpha\delta^2(T=0)$ where $\alpha = 12.7 \pm 0.8$. The fit is in good agreement with the data and reinforces the universal mean-field nature of the transition across the sulfur doped region of the phase diagram.
The distinct correlation between $T_{\mathrm{s}}$ and $\delta(T=0)$ in Fig.~\ref{fig:parameters}(c) demonstrates that the kink in the $T$ dependence of $a$ for the sample with $x = 0.16(7)$ ($d\rho/dT$ shown in Fig.~\ref{fig:fig1}(d)) cannot be associated with a structural transition as the magnitude of the feature should be near that of the sample with $x = 0.15(2)$, but is small in comparison. Additionally, the data point in question is within the error of the measurement.  

\subsection{$T$-dependence of the Carrier Density and the Shape of the Fermi Surface}

The analysis presented in this work assumes a mean-field-like reduction in the Fermi surface volume (and therefore $n(T)$) for all $x$, informed by the temperature dependence of $\delta$ and ARPES. The resulting $n(T)$ has two separate smooth regimes: one between $T = 300$ K and $T_{\mathrm{s}}$ that reflects the change in chemical potential, and one between $T_{\mathrm{s}}$ and $T=0$ K that represents the shrinkage and deformation of all the pockets due to the onset and growth of nematic order. Using this method we cannot capture the precise functional form of the temperature dependence of $n(T)$ below $T_{\mathrm{s}}$, such as the presumed feature that the vanishing of the second electron pocket would cause. The linear coupling between $\delta$ and the electronic nematic order parameter does however allow us to present the trends in $n_x(T)$ shown in Fig.~\ref{fig:drude_temperature}(a) as a holistic result, where particulars of the true electronic structure may cause additional features but will not affect the overall form of the reduction. Tight-binding modeling can offer insight into how the incorporation of the pocket-specific distortion can add features to the form of $n(T)$, but without additional spectroscopic data it is difficult to accurately locate the temperatures at which these features occur.

The microscopic origin of the apparent loss of the second electron pocket remains uncertain. ARPES measurements performed under uniaxial strain \cite{WATSON2017} suggest that the second electron pocket progressively loses spectral weight on entering the nematic phase, interpreted as a loss of quasiparticle coherence. By contrast, tight-binding descriptions such as the one described above typically attribute the effect to a nematicity-induced band shift that moves this pocket above the Fermi level, causing its Fermi surface to shrink and eventually vanish through a conventional Lifshitz-like evolution. Within the simplified model presented here, if incoherent charge is simply lost, as in the former picture, these two scenarios are not readily distinguished, as both correspond to a reduction in the density of coherent carriers contributing to transport. However, how the electrical conductivity of this incoherent charge should be treated is unclear. Another possibility is that if the pocket becomes incoherent and its contribution to the conductivity is {\it not} negligible, the present model would overestimate the reduction in carrier density and hence the drop in scattering rate. Measurements that separately probe the carrier density, such as Hall effect experiments across the nematic transition, could help distinguish between these scenarios and provide a more quantitative assessment of the transport-active carrier population. We do however note that multi-carrier fits to non-linear Hall effect data are challenging \cite{CULO2021}.

Our results indicate that a strongly temperature-dependent carrier density should be regarded as a fundamental ingredient of transport models for \FeSeS~ in this range of stoichiometries. Transport and optical analyses sometimes attribute the temperature dependence of quantities such as the resistivity, Hall coefficient, and magnetoresistance primarily to changes in the scattering rate \cite{CHINOTTI2018}. The present results suggest that this assumption is over-simplistic in the nematic state, where substantial changes in carrier density arise directly from the evolving Fermi surface. Incorporating this experimentally constrained evolution of the Fermi volume is therefore likely to be essential for quantitative descriptions of the Hall effect, magnetoresistance, and other multiband phenomena across the nematic phase diagram. More broadly, these findings emphasize that nematicity in FeSe should not be viewed solely as a modification of scattering or electronic anisotropy, but also as a reconstruction of the electronic structure that fundamentally alters the number of carriers contributing to transport.

Finally, while the marked drop in $n(T)$ due to the Fermi surface distortion inside the nematic phase has been shown to have a profound effect on the transport properties of ~\FeSeS, this effect decreases with increasing $x$ (see Fig.~\ref{fig:drude_temperature}). By contrast, studies of the low temperature charge transport in ~\FeSeS have demonstrated that signatures of quantum criticality \textit{increase} with $x$ up to $x_\mathrm{c}$, the endpoint of the nematic phase and a putative nematic quantum critical point. This is seen most notably as a divergence in $A$ at $x_\mathrm{c}$, where $A$ is the coefficient of the low temperature $T^2$ resistivity \cite{LICCIARDELLO2019a,LICCIARDELLO2019b,AYRES2022} and the persistence of $T$-linear resistivity down to the lowest temperatures at $x_\mathrm{c}$ \cite{LICCIARDELLO2019a,BRISTOW2020}.

\subsection{Form of the Scattering Rate}

The Drude scattering rate calculated from the measured resistivity and the carrier density extracted from the changes in Fermi surface volume is shown in Fig.~\ref{fig:drude_temperature}(b). This analysis suggests a loss of scattering below $T_{\mathrm{s}}$ for all three samples with $x<x_\mathrm{c}$, with the magnitude of the drop in $\tau_{tr}^{-1}$ reducing with increasing $x$. The direct correspondence between the drop in $\tau_{tr}^{-1}$ and the drop in $n(T)$ implies that the loss of scattering is a direct consequence of the Fermi surface reconstruction and the suppression of carriers below $T_{\rm s}$. The dominant scattering mechanism in stoichiometric FeSe has several potential origins which may offer an explanation for the form of $\tau_{tr}^{-1}$.

The mean field form of $\delta(T)$ and the Curie-Weiss form of the nematic susceptibility \cite{HOSOI2016} imply that short-range fluctuations of the nematic order parameter do not have a large effect on scattering in \FeSeS. Indeed, it has been suggested that the linear coupling between nematicity and lattice strain could serve to suppress short-range order parameter fluctuations and result in mean-field behavior over an extended temperature range \cite{KARAHASANOVIC2016}. However, pair distribution function measurements have detected local (smaller than $\sim$40 nm) fluctuating orthorhombic structural distortions in FeSe that persist up to at least 300 K and deep inside the low-$T$ nematic phase \cite{FRANDSEN2019,KOCH2019}. Bulk-averaged XRD measurements such as those reported here are not sensitive to deformations on these length scales \cite{WANG2020}, meaning that mean-field behavior could be observed \textit{despite} the presence of strong local fluctuations. This suggests that structural/nematic fluctuations could constitute a considerable source of scattering in \FeSeS~ at all temperatures.

Above $T_{\rm s}$, $\tau_{tr}^{-1}(T)$ is quasi-linear (prior to the onset of saturation near room temperature), making electron-phonon scattering a natural candidate for the dominant scattering mechanism. Supporting this, recent Raman scattering studies of phonon excitations near $T_\mathrm{s}$ in FeSe have detected electron-phonon coupling near the transition that is strongly enhanced by nematic fluctuations \cite{BLAGOJEVIC2026}. As electron-phonon scattering is tied to the local lattice symmetry, it is expected to be highly anisotropic and subsequently show a distinct change in character below $T_\mathrm{s}$, potentially consistent with our inferred form of $\tau_{tr}^{-1}(T)$. Additionally, DFT-DMFT calculations have shown that the electron-phonon coupling strength is orbital-dependent and has a similar pressure dependence to that of $T_\mathrm{c}$, suggesting that strong local electron-phonon coupling has a significant effect on the electronic properties of FeSe \cite{MANDAL2014}.

The change in scattering below $T_\mathrm{s}$ can also potentially be ascribed to an overall decrease in electron-electron scattering due to changes in orbital-selective spin fluctuations. These fluctuations are hypothesized to be a source of superconducting pairing in this system \cite{BENFATTO2018}, and strong spin fluctuations have been detected in FeSe at ambient pressure \cite{WIECKI2018,WANG2016}. In this scenario  spin fluctuations at different $Q$ vectors only involve specific orbitals, and constitute a potential driving mechanism for the nematic instability \cite{FANFARILLO2018}. The magnitude of the fluctuations is proposed to exhibit significant anisotropy concomitantly with the deformation and shrinking of the Fermi surface due to orbital ordering \cite{FANFARILLO2016}, and therefore provides a natural candidate for explaining the form of $\tau_{tr}^{-1}(T)$. 

Of course, the form of $\tau_{tr}^{-1}(T)$ as discussed here is derived from the single-band isotropic Drude model, which is known to be insufficient for fully describing the transport in \FeSeS \cite{CULO2021}, as well as being an average response between the scattering in the crystallographic $a$ versus $b$ directions due to the sample twinning. The $\tau_{tr}^{-1}(T)$ data can however demonstrate qualitatively how the Fermi surface deformation and the ensuing loss of charge carriers must have a considerable effect on the electronic transport across $T_{\mathrm{s}}$, and therefore how the dramatic change in $n(T)$ is an indispensable ingredient for deciphering the potential role(s) of nematic, magnetic, and quantum critical fluctuations in this system.

In order to differentiate between different scattering mechanisms is is necessary to model and measure the specific magnitude of the scattering rate at each point around the Fermi surface. This could be achieved using angle-dependent magnetoresistance or combined high field magnetoresistance and Hall effect data. Modeling the evolution of different scattering mechanisms as a function of both S-substitution and hydrostatic pressure (which is both a cleaner tuning parameter and induces a static magnetic phase at low temperatures \cite{MATSUURA2017}), would further help to distinguish between different scattering models for \FeSeS.

\section{Conclusions}
The temperature dependence of the orthorhombic distortion of S-substituted FeSe has been measured for the first time. The temperature corresponding to the bifurcation of the $a$ and $b$ lattice parameters and therefore the true structural and electronic transition temperature $T_{\mathrm{s}}$ is found to coincide with the temperature of a local minimum in $d\rho/dT$. Near $x_\mathrm{c} \sim 0.16$ however we find that it is not possible to distinguish between nematic and non-nematic samples purely from the resistive anomaly. This is likely due to the proximity of $T_{\mathrm{s}}$ both to the superconducting fluctuations regime \cite{KASAHARA2016} and the onset of quantum critical transport behavior at or near the putative nematic quantum critical point \cite{LICCIARDELLO2019a}. It is therefore necessary to have an alternative method for measuring $T_{\mathrm{s}}$ for $x\geq0.15$, low-temperature XRD being an ideal option. Due to the large value of $\delta T_\mathrm{s}/\delta x$ near $x_\mathrm{c}$, a small amount of doping inhomogeneity will mean that a sample will also experience a greater range of transition temperatures, naturally widening and blurring the resistive features and potentially leading to a decrease in the slope of $\delta(T)$ directly below the transition temperature of the majority phase.

The XRD-derived orthorhombicity $\delta(T)$ follows a mean-field form for all samples with a discernible $T_{\mathrm{s}}$. As $x$ increases, $\delta(T=0)$ reduces in size, in agreement with spectroscopic measurements that indicate that \FeSeS~ experiences less Fermi surface distortion with increasing $x$. The fact that $\rho(T)$ and the magnetoresistance show stronger low-$T$ non-Fermi liquid behavior in this region supports the concept that remote quantum critical fluctuations dominate the transport in the vicinity of $x_\mathrm{c}$ \cite{LICCIARDELLO2019a,LICCIARDELLO2019b}.

Tight-binding calculations indicate that due to the Fermi surface deformation and subsequent loss in volume, the carrier density $n$ has a marked temperature dependence below $T_{\mathrm{s}}$. This may have robust implications for the analysis of (magneto)transport experiments in \FeSeS~. We demonstrate one potential consequence of this result by extracting the averaged Drude scattering rate $\tau_{tr}^{-1}(T)$ from $n(T)$ and $\rho(T)$, which shows a distinct drop below $T_{\mathrm{s}}$. We suggest possible causes of this feature, but note that without greater knowledge of the angular dependence of the scattering rate around the Fermi surface, it is not possible to distinguish between them.

\section{Methods}

\subsection{Samples}

Single crystals were grown using a KCl/AlCl$_3$ chemical vapor transport method with a typical source temperature of 420 $^\circ$C, a deposition zone temperature of 230 $^\circ$C and a growth duration of 200 hours. It was noted that nominal sulfur concentrations $x$ were higher than those determined via energy-dispersive x-ray spectroscopy (EDX), which is consistent with other studies \cite{BRISTOW2020}. EDX data were taken using a scanning electron microscope with an electron beam accelerating voltage of 20 kV and an Oxford Instruments UltimMax EDS detector. They were analyzed using the Oxford Instruments AZtec software. The values of $x$ quoted in the text are averages of 5 EDX spectra taken over 100 $\mu$m $\times$ 100 $\mu$m regions of each sample. 

\subsection{Resistivity measurements}

Sample resistivities were measured using a standard a.c. lock-in amplification technique. Excitation currents were typically of the order 1 mA with a frequency between 20 and 100 Hz. Samples were cut using a razor blade into a rectangular geometry with approximate typical dimensions of 50 $\mathrm{\mu m}$ $\times$ 250 $\mathrm{\mu m}$ $\times$ 500 $\mathrm{\mu m}$ (thickness, width, length). Electrical contact was made to the samples by sputtering gold contact pads onto the sample surface and attaching gold wires to the gold pads using DuPont 4929 silver paint. Typical contact resistances were less than 5 $\Omega$ and were stable over time.

\subsection{X-ray diffraction}

Low temperature X-ray diffraction measurements were performed using a D500-HR-4K low-temperature diffractometer operating in Bragg–Brentano geometry with Cu K$\alpha_{1,2}$ radiation. The sample was cooled using a closed-cycle helium refrigeration system, while temperature control was provided by a low temperature cryostat (101J Cryocooler ColdEdge), ensuring temperature stability better than 0.1 K. The sample chamber was filled with helium gas to facilitate effective thermal contact between the sample and the cold finger. Sample alignment along the $\varphi$-direction was achieved using a piezoelectric rotator. This setup allowed measurements to be carried out over a temperature interval of 2.6–300 K. Diffracted intensity was recorded using a Mythen 1K position-sensitive detector. Owing to limitations in sample alignment, only diffraction peaks in the same azimuth could be acquired during each temperature cycle, so the sample experienced several temperature cycles during the measurement. The data were acquired during the heating of the sample.

\section{Acknowledgments}
We thank Luke Rhodes, Nicholas Popiel and Tim Huijbregts for many insightful discussions. X-ray diffraction experiments were performed in the Materials Growth and Measurement Laboratory (mgml.eu), which is supported within the program of Czech Research Infrastructures (project no. LM2023065). This work was also supported by HMFL-FELIX, member of the European Magnetic Field Laboratory (EMFL). This work was partially supported by the Engineering and Physical Sciences Research Council (UK) grant 'Advanced Nanofabrication for Quantum Material Exploration' [Grant No.~EP/Y015428/1].
M.A. also acknowledges the support of the Engineering and Physical Sciences Research Council [Grant No.~EP/W524414/1]. J.A. acknowledges the support of a Leverhulme Trust Early Career Fellowship.
\section{Declaration of Interests}
The authors declare no competing interests.

\printbibliography

\newpage
\section{Supplementary Information}

\subsection{$c$-axis data}

\begin{figure}[!h]
	\centering
	\includegraphics[width=0.999\textwidth]{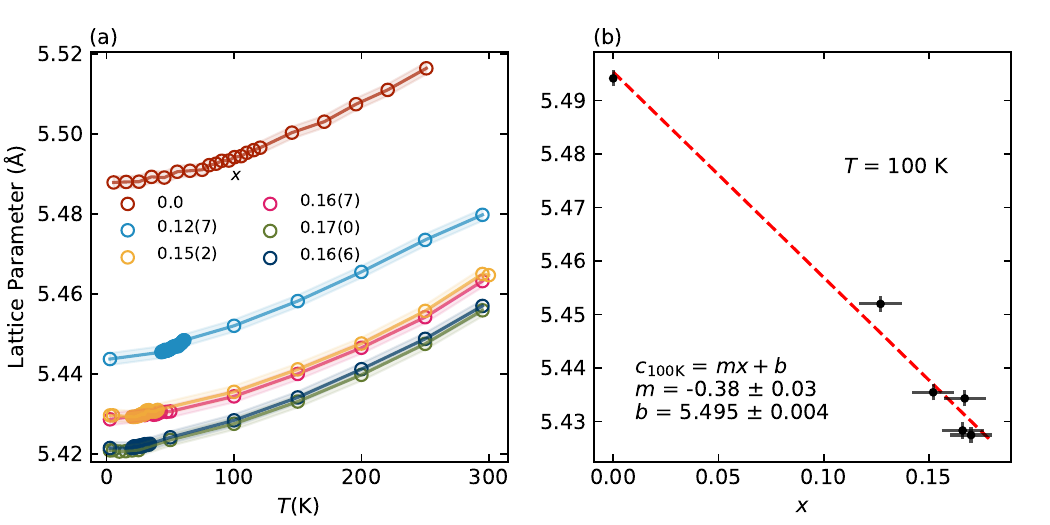}
    \caption{(a) XRD-derived $c$-axis lattice parameter as a function of temperature for different dopings. Data and errors for $x$ = 0 are reproduced from Khasanov \textit{et al.} \cite{KHASANOV2010} for comparative purposes. The shaded region represents the root mean squared error. (b) $c$-axis lattice parameter at 100 K for each sample as a function of $x$. The red dashed line is a fit to the data of the form $c_{100K}=mx+b$. Errors in $m$ and $b$ represent one standard deviation as derived from the fitting procedure and are quoted to one significant figure. Error bars for $x$ are representative of the standard spread of values from EDX measurements of each crystal.}
\label{fig:c_axis}
\end{figure}

The $c$-axis lattice parameter was also measured for all samples, and is shown in Fig.~\ref{fig:c_axis}(a) as a function of temperature. Data for pure FeSe from Khasanov \textit{et al.} \cite{KARAHASANOVIC2016} has been reproduced on the same plot for comparative purposes. The evolution with $x$ of $c$ at 100 K is shown in Fig.~\ref{fig:c_axis}(b) and shows an approximately linear relationship. The errors in $c$ are significantly smaller than those in $x$ due to the higher precision of the measurement technique. Additionally, as XRD is a bulk probe while EDX typically penetrates at most a few $\mu$m into the sample, the value of $c$ can potentially be used to determine a more accurate value of the true, bulk-averaged sample doping. Values of $a$ and $c$ at 100 K are shown for each sample in Table 1.

\begin{table}[!htb]
\begin{center}
\begin{tabular}{ |c||c|c|  }
\hline
Doping ($x$) & $a_{100K}$ (\AA) $\pm 0.0015$& $c_{100K}$ (\AA) $\pm 0.0015$\\
\hline
0.12(7) & 5.3025 & 5.4519\\
0.15(2) & 5.3018 & 5.4354\\
0.16(7) & 5.2970 & 5.4343\\
0.17(0) & 5.2933 & 5.4274\\
0.16(6) & 5.2915 & 5.4283\\
\hline
\end{tabular}
\vspace{0.5cm}
\caption{Values of $a$ and $c$ at 100 K for each $x$. At this temperature $a$ = $b$ for all samples.}
\end{center}
\end{table}

\newpage
\subsection{Tight Binding Parameters}

The tight binding parameters are listed below. For equations refer to Rhodes \textit{et al.} \cite{RHODES2021}. Energies are in units of eV.

\textbf{\underline{2D parameters}}
\begin{align*}
t^{11}_{11} &= 0.01818   & t^{10}_{16} &= -0.03133   & t^{11}_{33} &= 0.02433 \\
t^{20}_{11} &= 0.00093   & t^{21}_{16} &= -0.00231   & t^{20}_{33} &= 0.00096 \\
t^{11}_{13} &= -0.01226i & t^{10}_{18} &= 0.11516i   & t^{02}_{33} &= -0.00717 \\
t^{11}_{15} &= -0.01817  & t^{10}_{27} &= -0.04988   & t^{22}_{33} &= 0.00758 \\
t^{11}_{22} &= -0.01669  & t^{10}_{29} &= -0.09492i  & t^{10}_{38} &= 0.00868 \\
t^{11}_{23} &= 0.01484i  & t^{10}_{2,10} &= 0.059659 & t^{21}_{38} &= -0.00493 \\
t^{11}_{34} &= 0.01650   & t^{11}_{35} &= 0.00569i   & t^{10}_{4,10} &= -0.00902i \\
t^{10}_{49} &= 0.05023   & t^{21}_{49} &= -0.00008 \\
\epsilon_{1} &= 0.03405  & \epsilon_{2} &= 0.02000   & \epsilon_{3} &= 0.00310 \\
\epsilon_{4} &= 0.00310  & \epsilon_{5} &= -0.19398
\end{align*}

\textbf{\underline{3D parameters}}
\begin{align*}
t^{101}_{16} &= 0.00270  & t^{001}_{11} &= 0        & t^{201}_{14} &= 0.00950i \\
t^{121}_{16} &= -0.00283 & t^{111}_{11} &= 0        & t^{101}_{19} &= 0.00333i \\
t^{101}_{18} &= 0.00150i & t^{201}_{11} &= 0.00013  & t^{121}_{19} &= 0.00517i \\
t^{001}_{33} &= 0.00183  & t^{101}_{38} &= 0.00300  & t^{121}_{49} &= 0.00100 \\
t^{201}_{33} &= -0.00133 & t^{121}_{38} &= -0.00050 & t^{101}_{49} &= 0.00217 \\
t^{021}_{33} &= 0.00333  & t^{101}_{39} &= 0.00250
\end{align*}

\textbf{\underline{Spin--orbit coupling}}
\begin{align*}
\lambda_{z} &= 0.01900 & \lambda_{x/y} &= 0.00500
\end{align*}

\textbf{\underline{Nematic and Hartree terms}}
\begin{align*}
\Phi^{h}_{xz,yz} &= 0.00700    & \Phi^{e}_{xz,yz} &= -0.01400 & \Phi_{4} &= 0.02800 \\
\Delta\epsilon_{xy} &= 0.02800
\end{align*}

\subsection{Calculation of $V$}
The tight-binding calculations generate results for the 1-Fe unit cell of FeSe, which is rotated at 45$^\circ$ to the true 2-Fe unit cell of the iron chalcogenide materials (the 2-Fe Brillouin zone is therefore half the size of the 1-Fe Brillouin zone) \cite{JOHNSTON010}. The lattice parameters as measured by XRD are those of the 2-Fe unit cell. The lattice parameters of the two unit cells relate to each other as follows: $c_{1\mathrm{Fe}} = c_{2\mathrm{Fe}}$, $a_{1\mathrm{Fe}} = a_{2\mathrm{Fe}}/\sqrt{2}$ and $b_{1\mathrm{Fe}} = b_{2\mathrm{Fe}}/\sqrt{2}$. We convert the tight-binding Fermi surface volume into the true Fermi surface volume by appropriately re-scaling $k_x$, $k_y$ and $k_z$ to account for both the change from the 1-Fe to the 2-Fe unit cell and the decrease in volume of both unit cells with increasing $x$ (which is directly observed from the XRD data shown in Fig.~\ref{fig:fig1}, Fig.~\ref{fig:parameters} and supplementary Fig.~\ref{fig:c_axis}). 

\newpage
\subsection{Fits to the Orthorhombicity}

\begin{table}[!htb]
\begin{center}
\begin{tabular}{ |c||c|c|c|  }
\hline
Doping ($x$) & $T_{\mathrm{s}}$ (K)& $\delta(T = 0)$ & $\beta$\\
\hline
0 & 88.9 $\pm 0.05$ & 2.671 $\pm 0.004$& 1.89 $\pm 0.01$\\
0.12(7) & 56.1 $\pm 0.09$& 2.13 $\pm 0.02$& 1.65$\pm 0.04$\\
0.15(2) & 31.0 $\pm 0.1$& 1.28 $\pm 0.01$& 1.25 $\pm 0.05$\\
\hline
\end{tabular}
\vspace{0.5cm}
\caption{Fitting parameters for closed-form mean-field fits shown in Fig.~\ref{fig:parameters}, with one $\sigma$ errors quoted to one significant figure.}
\end{center}
\end{table}

\subsection{Resistivity}

\begin{figure}[!h]
	\centering
	\includegraphics[width=0.5\textwidth]{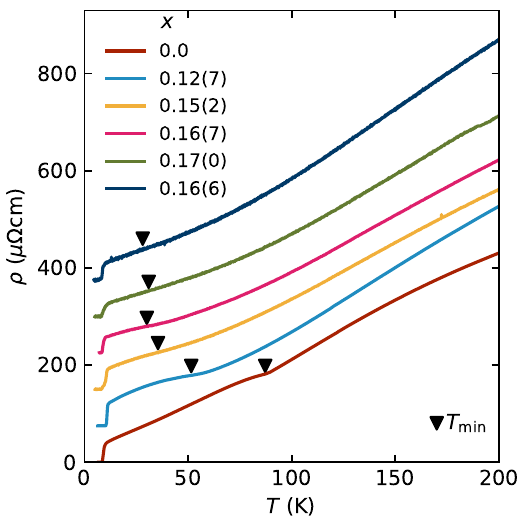}
    \caption{Resistivity vs temperature for the samples whose crystallography was measured as part of this study, along with the additional FeSe ($x=0$) sample used in conjunction with the literature XRD data from Kothapalli \textit{et al.} \cite{KOTHAPALLI2016} and Khasanov \textit{et al.} \cite{KHASANOV2010}. The curves are separated vertically in $y$ by 75 $\mu\Omega$cm for clarity. The locations of $T_\mathrm{min}$, the temperature of the minimum in $d\rho/dT$ as shown in Fig.~\ref{fig:fig1}, are demarcated on each curve by black arrows.}
\label{fig:rt}
\end{figure}

\end{document}